\documentclass[12pt]{article}
\usepackage[adobe-utopia]{mathdesign}
\usepackage{amsmath,amsthm,tcolorbox,etoolbox}
\usepackage{natbib,setspace,secdot}
\usepackage{pstricks,pst-mjo}

\makeatletter
\patchcmd{\env@cases}{1.2}{1}{}{}
\makeatother

\usepackage[T1]{fontenc}

\makeatletter

\newenvironment{stepproof}[1][\proofname]{\par
  \pushQED{\hspace{\fill}\(\vartriangleleft\)}%
  \normalfont \topsep6\p@\@plus6\p@\relax
  \trivlist
  \item[\hskip\labelsep
        \itshape
    #1\@addpunct{.}]\ignorespaces
}{%
  \popQED\endtrivlist\@endpefalse
}
\makeatother

\definecolor{verylightblue}{rgb}{0.85,0.92,1}
\definecolor{lightblue}{rgb}{0.7,0.8,1}
\definecolor{lightyellow}{rgb}{1,1,0.7}
\definecolor{mediumblue}{rgb}{0.4,0.6,1}
\definecolor{lightred}{rgb}{1,0.8,0.8}
\definecolor{mediumred}{rgb}{1,0.6,0.6}
\definecolor{verylightred}{rgb}{1,0.9,0.9}
\definecolor{lightgreen}{rgb}{0.8,1,0.8}
\definecolor{darkgreen}{rgb}{0.2,1,0.2}
\definecolor{lightorange}{rgb}{1,0.7,0.45}
\definecolor{purple}{rgb}{0.8,0,0.8}
\definecolor{darkpurple}{rgb}{0.5,0,0.5}
\definecolor{darkredpurple}{rgb}{0.7,0,0.8}
\definecolor{lightyellowpurple}{rgb}{0.8,0.5,0.8}

\definecolor{LightYellowOrange}{cmyk}{0, 0.2, 0.8, 0}
\definecolor{LightOrange}{cmyk}{0, 0.3, 0.43, 0}

\definecolor{TELinkColor}{rgb}{0, 0, 0.6}%
\usepackage[hidelinks,pagebackref,colorlinks,urlcolor=blue,citecolor=TELinkColor,%
  linkcolor=TELinkColor,plainpages=false,breaklinks,%
  bookmarksnumbered,bookmarksopen=true,bookmarksopenlevel=0,%
  hyperfootnotes=true]{hyperref}
\usepackage{tebakref,hypcap}

\makeatletter
\newcommand{\myHyperlink}[2]{%
        \ifcsname r@TARGET#1\endcsname
          \hyperlink{#1}{#2}%
        \else
        \hyperlink{#1}{\color{red}#2}%
        \fi
}

\newcommand{\myHypertarget}[2]{%
        \label{TARGET#1}%
        \hypertarget{#1}{#2}%
}
\makeatother

\newtheorem{assumption}{Assumption}

\newif\ifdraft
\draftfalse

\usepackage{graphicx}

\newtheorem{lemma}{Lemma}
\newtheorem{proposition}{Proposition}

\newtheorem{step}{Step}

\theoremstyle{definition}
\newtheorem{definition}{Definition}

\sectiondot{section} 

\def\smallfrac#1#2{\text{\raisebox{1pt}{\(\scriptstyle\frac{#1}{#2}\)}}}

\def\realR{\mathbb{R}} 

\begin{document}

\date{2026.12.8\\\small First version 2024.8.28}
\title{Sequential entry into electoral competition\\when the possibility of ties is limited}
\author{Martin J. Osborne\thanks{Department of Economics, University of Toronto; \texttt{martin.osborne@utoronto.ca}. I thank John Duggan and Jeffrey Rosenthal for  helpful discussions and Claude (Opus 5.5) for detailed comments that led to significant improvements in the argument and exposition.  \copyright\ 2024--2026 \hbox{Martin} J. Osborne.  This work is licensed under the \href{https://creativecommons.org/
licenses/by-nc-nd/4.0/}{Creative Commons Attribution-NonCommercial-NoDerivs
license (BY-NC-ND 4.0)}.}}

\maketitle

\vspace*{-8mm}

\sloppy

\begin{quote}
\begin{center}
Abstract
\end{center}
The members of a finite set of office-motivated politicians choose sequentially whether to become candidates in an electoral competition.  Each candidate chooses a position from a set \(X\) that is a (possibly strict) subset of the set of all positions. I show that if \(X\) is a subset of the real line,  a tie is possible only among candidates who choose the same position, a candidate wins  only if her vote share is at least as large as any other candidate's vote share, and  \(X\) contains points close to and both less than and greater than the median of the citizens' favorite positions, then in every subgame perfect equilibrium the first and last politicians to move enter at one of the members of \(X\) closest to the median of the citizens' favorite positions and the remaining politicians do not enter.
The assumption about ties is satisfied if the winner of the election is chosen from among the candidates with the highest vote shares by a mediator with strict preferences over positions or if the set \(X\) does not admit ties at distinct \hbox{positions}.\end{quote}

\newpage

\section{Introduction}
The members of a set of politicians decide  whether to stand as candidates in an election. Which ones choose to stand, and what positions do they take?

Hotelling suggested modeling the set of positions as a line and argued that if the number of politicians is two, then competition for votes will lead each of them  to ``strive to make its platform as much like the other's as possible'' (\citealt[54]{Hotelling1929EJ}). One formalization of his idea is a strategic game in which the players are the politicians and each politician's set of actions is the set of possible positions plus the option not to compete.  In the background is a continuum  of citizens,  each of whom has a favorite position; the distribution of favorite positions is assumed to be nonatomic with support an interval.  Each citizen  votes for a candidate whose chosen position is closest to her favorite position.  
Each politician prefers winning outright to tying, tying to staying out, and staying out to entering and losing.
  This strategic game has a unique Nash equilibrium, in which both politicians become candidates and choose the (unique) median  of the citizens' favorite positions.

This model nicely captures Hotelling's idea, but is not useful for thinking about electoral competition with more than two politicians, because in that case it generally does not possess Nash equilibria (\citealt[Section~10.1]{Osborne2025}).  As an alternative, the politicians' actions may be modeled as sequential.  Specifically, assume that the politicians move in a fixed order.  If there are two of them, then the resulting extensive game with perfect information has a unique subgame perfect equilibrium, the outcome of which is that both politicians enter and choose the median of the citizens' favorite positions, as in the Nash equilibrium of the strategic game.  If there are three of them, then the extensive game has a unique subgame perfect equilibrium outcome, in which the first and last politicians enter and choose the median and the second one stays out of the race (\citealt[Proposition~10.4]{Osborne2025}). If there are four or more politicians, no characterization of the set of subgame perfect equilibrium outcomes is known; \citet{CorreaOsborne2026} and \citet{Dagaev2026} study some examples.

A feature of these models that complicates their analysis is the possibility that candidates tie for the highest number of votes.
In fact,  ties play a  role in the analysis that seems to be out of proportion to their significance in the strategic reasoning of actual politicians.  I explore the implications of assuming that  ties occur only if the candidates' positions are identical: no tie is possible between candidates whose positions differ. One rationale for this assumption is that  if candidates whose positions differ tie for the highest vote share, the winner is selected deterministically by a mediator with strict preferences over the set of possible positions. Another rationale is that  the number of positions possible for candidates is finite and for no configuration of positions are any candidates whose positions differ tied for the highest vote share.

In the model, the set \(X\) from which each candidate chooses a position is a (possibly strict) subset of the set of all positions. I\ show (\autoref{p:generalOneDimension}) that if the set of all positions is the real line, and (\textit{i})~candidates whose positions are the same win with the same probability, (\textit{ii})~any two candidates~have positive probabilities of winning only if their positions are the same,  (\textit{iii})~a candidate wins only if her vote share is at least as high as every other candidate's vote share, and (\textit{iv})~the set \(X\) contains points close to the median of the citizens' favorite positions, then the game has a unique subgame perfect equilibrium outcome, and in this outcome the first and last politicians to move choose one of the members of  \(X\) closest to the median of the citizens' favorite positions and no other politician competes in the \hbox{election}.

 This result is at least superficially related to an argument apparently first given in print by \citet[163--165]{Droop1881JSSL} that majority rule tends to lead to two-candidate electoral competition.\footnote{The argument is often referred to as Duverger's Law.  \citet[754]{Riker1982APSR} writes ``It is customary to call the law by Duverger's name, not because he had much to do with developing it but rather because he was the first to dare to claim it was a law.''}

\section{Model}

I analyze extensive games with perfect information in which each player in the set \(N=\{1,\dots,n\}\) in turn  chooses either a \textit{position}, in which case she becomes a \textit{candidate} in an election, or not to compete, an action I\ denote \(\phi\).  I assume that the set of possible positions,  \(X\),  is a nonempty closed subset of \(\realR^q\) for some \(q\ge 1\) and that the outcome of the election is given by  a collection \((p_i)_{i\in N}\) of functions, where each function \(p_i\) associates with each action profile the probability that \(i\) wins the election.  

\begin{definition}\myHypertarget{d:electionGame}{}
 An \textit{election game} \(\langle X,n,c,b,(p_i)_{i=1}^n\rangle\), where
\begin{itemize}
\item    \(X\) is  a nonempty closed subset of \(\realR^q\) for some  integer \(q\ge 1\) (the set of positions possible for candidates)
\item 
\(n\ge 2\) is an integer (the number of politicians)

\item  \(c>0\) (the cost of running) and \(b>nc\) (the benefit of winning) are numbers
\item  for each \(i\in\{1,\dots,n\}\), \(p_i:(X\cup\{\phi\})^n\to[0,1]\) with \(p_i(a)=0\) if \(a_i=\phi\) and \(\sum_{\{j\in N: a_j\in X\}}p_j(a)=1\)  whenever \(\{j\in N:a_j\in X\}\ne\varnothing\) (\(p_i(a)\) is the probability that  politician~\(i\) wins when the action profile is \(a\))
\end{itemize}is  an extensive game with perfect information with the following components.
\begin{description}
\item[Players] \(N=\{1,\dots,n\}\). 
\item[Terminal histories (outcomes)] \(\{(a_1,\dots,a_n):a_i\in X\cup\{\phi\}\text{ for all }i\in N\}\).
\item[Player function] \(P(h)=k+1\) for every history~\(h\) of length \(k\), for all \(k\in\{0,\dots,{n-1}\}\).
\item[Payoff function] For each terminal history~\(a\), the payoff of  each player~\(i\in N\) is
\[\begin{cases}
p_i(a)b-c       &\text{if \(a_i\in X\)}\\
0       &\text{if \(a_i=\phi\).}
\end{cases}\]
\end{description}
\end{definition}

I assume that \(b>nc\) so that if all \(n\) players become candidates and win with the same probability, their common payoff is positive, and hence each of them prefers to be a candidate than to stay out of the competition.

 I study subgame perfect equilibria  of election games.  I refer to  a terminal history of the game (a sequence of actions, one for each player) as an \textit{outcome}, and to a terminal history that is generated by a subgame perfect equilibrium as a \textit{subgame perfect equilibrium outcome}.

The only restriction on the functions \(p_i\) imposed by the definition is that a player who does not enter the competition does not win. I  now discuss additional restrictions. I assume first that the probabilities of winning depend only on the players' actions, not on their names.
\begin{assumption}[Anonymity]\label{a:anonymity}
For any permutation \(\rho:N\to N\) and outcome \(a\), define the outcome \(a'\) by \(a'_i=a_{\rho(i)}\) for all \(i\in N\). Then \(p_i(a')=p_{\rho(i)}(a)\) for all \(i\in N\).
\end{assumption}
In particular, for any players \(i\) and \(j\) and any outcome \(a\) for which  \(a_i=a_j\) we have \(p_i(a)=p_j(a)\).

My next assumption is more consequential:  two players win with positive probability \textit{only} if they choose the same action.

\begin{assumption}[No dispersed ties]\label{a:winnersSamePosition}
 For any players~\(i\) and \(j\) and any outcome \(a\) for which \(p_i(a)>0\) and \(p_j(a)>0\) we have  \(a_i=a_j\).\end{assumption} 

 This assumption distinguishes my model
from previous analyses.  In the last two subsections of the paper I discuss two models of the determination of the functions \(p_i\) that imply the assumption.  In one case, ties are broken by an external agent with strict preferences over the set of positions.  In the other case, the set \(X\) of possible positions simply does not admit ties: for no profile of positions do any candidates whose positions differ tie. 
 
\begin{lemma}\label{l:candidatesWin}
Under Assumptions~\ref{a:anonymity} and \ref{a:winnersSamePosition}, every \myHyperlink{d:electionGame}{election game} has a subgame perfect equilibrium, and for each  subgame perfect equilibrium there is a position~\(x\) such that every candidate's position is \(x\) and player~\(n\) is one of the candidates.\end{lemma}

\begin{proof}

Assumptions~\ref{a:anonymity} and \ref{a:winnersSamePosition}, together with the
requirement that the candidates' probabilities of winning sum to~\(1\), imply that
every player's probability of winning is either \(0\) or \(1/k\) for some
\(k\in\{1,\dots,n\}\). Thus every player's payoff takes one of finitely many values,
so that after every history the player who moves has an optimal action, and
backward induction yields a subgame perfect equilibrium.

Now fix a subgame perfect equilibrium. Every candidate wins with positive
probability, since otherwise she could increase her payoff from \(-c\) to \(0\) by
not entering. Hence by \autoref{a:winnersSamePosition} all candidates' positions
are the same, say~\(x\).

Suppose that player~\(n\) is not a candidate. If no other player is a candidate,
then player~\(n\) can enter at any position and win with probability~\(1\),
increasing her payoff from \(0\) to \(b-c>0\). If \(k\ge 1\) other players are
candidates, then if player~\(n\) enters at~\(x\), all \(k+1\) candidates share the
same position, so by \autoref{a:anonymity} each wins with probability
\(1/(k+1)\ge 1/n\). Player~\(n\)'s payoff then increases from \(0\) to at least
\(b/n-c>0\). In both cases player~\(n\) has a profitable deviation, so she is
a candidate.
\end{proof}

To specify the additional restrictions on the functions \(p_i\) that I assume,  I need to describe how the vote share of each candidate is determined.

I\ assume that in the background is a continuum of citizens, each of whom has a favorite point in \(\realR^q\). (These
points may or may not be members of \(X\).) 
I extend the model of an election game by specifying the distribution of these favorite points.

\begin{definition}\myHypertarget{d:electionGameWithVoterDist}{}
 An \textit{election game with a voter distribution} consists of an \myHyperlink{d:electionGame}{election game} \(\langle X,n,c,b,(p_i)_{i=1}^n\rangle\) and a  probability measure \(F\) on \(\realR^q\) that assigns measure zero to every hyperplane, where \(X\subseteq\realR^q\) (for example, \(F\) is absolutely continuous with respect to Lebesgue measure). 
\end{definition}

Note that for \(q=1\), the assumption on \(F\) is equivalent to the assumption that it is nonatomic (because in this case hyperplanes are points).

A position~\(x\) chosen by one or more candidates attracts the votes of all citizens whose favorite positions are closer to \(x\) than to any other position chosen by a candidate.  These votes are divided equally among the candidates whose positions are equal to \(x\).

Precisely, let \(\langle\langle X,n,c,b,(p_i)_{i=1}^n\rangle,F\rangle\) be an \myHyperlink{d:electionGameWithVoterDist}{election game with a voter distribution}, let \(a\) be a terminal history of the game, and let \(i\) be a player. Suppose that \(a_i\in X\) (player~\(i\) enters and chooses the position \(a_i\)) and denote by \(S_i(a)\) the set of players who choose the position  \(a_i\):
\begin{displaymath}
S_i(a)=\{j\in N:a_j=a_i\}.
\end{displaymath}
Then the \textit{vote share} \(v_i(a)\) of candidate~\(i\) for the terminal history~\(a\) is
the fraction \(1/|S_i(a)|\) of the measure, according to \(F\), of the voters whose favorite positions are closer to \(a_i\) than to the position of any player whose position is different from \(a_i\):
\begin{equation}\label{e:vi}
v_i(a)= \frac{F(\{x\in \realR^q:\|x-a_i\|<\|x-a_j\|\text{ for all } j\in N\setminus S_i(a)\text{ with }a_j\in X\})}{|S_i(a)|}.
\end{equation}
(Because \(F\) assigns measure zero to every hyperplane, the measure of voters whose favorite position is equidistant from \(a_i\) and the position of any player in \(N\setminus S_i(a)\) is zero.) 
If \(a_i=\phi\), then \(v_i(a)=0\). 

I assume that a candidate who receives either more than half of the votes or exactly half of the votes and more than any other candidate is elected with probability one.  
\begin{assumption}[Majority rule]\label{a:majorityWins}
If (\textit{i})~\(v_i(a)>\smallfrac{1}{2}\) or (\textit{ii})~\(v_i(a)=\smallfrac{1}{2}\) and \(v_i(a)>v_j(a)\) for all \(j\in N\setminus\{i\}\), where \(v_i\) is given in (\ref{e:vi}), then \(p_i(a)=1\).
\end{assumption}

\section{One-dimensional positions}
\subsection{General analysis}
I now restrict to election games in which the set of positions is one-dimensional, the support of the distribution of the voters' favorite positions is an interval, and this distribution has a unique median.

\begin{definition}\myHypertarget{d:oneDimElectionGameWithVoterDist}{}
 A \textit{one-dimensional election game with a voter distribution} is an \myHyperlink{d:electionGameWithVoterDist}{election game with a voter distribution} \(\langle\langle X,n,c,b,(p_i)_{i=1}^n\rangle,F\rangle\) for which \(X\subseteq\realR\) and the support of \(F\) is an interval.\end{definition}

For any \(x\in\realR\), I denote simply by \(F(x)\)  the fraction \(F((-\infty,x])\) of citizens with favorite positions at most \(x\), and denote by \(m\) the median of \(F\) (unique given that \(F\) is nonatomic and has support an interval). 
Define\label{mstarx} \(m^*(X,(p_i)_{i=1}^n)\) as follows.
If \(m\in X\), then \(m^*(X,(p_i)_{i=1}^n)=m\).  Otherwise, let
\(M(X)\) be the set of positions in \(X\) closest to \(m\):
\begin{equation}\label{e:Mx}
M(X)=\{x\in X:|x-m|\le |y-m|\text{ for all }y\in X\}.
\end{equation}
This set is nonempty because \(X\) is closed, and  it contains at most two positions.  If it contains one position,  \(m^*(X,(p_i)_{i=1}^n)\) is that position.   If it contains two positions, Assumptions~\ref{a:anonymity} and \ref{a:winnersSamePosition} imply that only one of them has the property that a candidate who chooses that position has a positive probability of winning in an election in which each of the positions is chosen by a single player and no other player competes in the election (and this probability is \(1\)); let \(m^*(X,(p_i)_{i=1}^n)\) be that position.
(\autoref{a:anonymity} implies that the winning position in such an election does not depend on the identity of the candidates.)

\begin{lemma}\label{l:atLeastTwoCandidates}
Let \(\langle\langle X,n,c,b,(p_i)_{i=1}^n\rangle,F\rangle\) be a \myHyperlink{d:oneDimElectionGameWithVoterDist}{one-dimensional election game with a voter distribution} that   satisfies  Assumptions~\ref{a:anonymity}, \ref{a:winnersSamePosition},  and \ref{a:majorityWins}.  In every subgame perfect equilibrium of this game at least two players are candidates, the position of every candidate is \(m^*(X,(p_i)_{i=1}^n)\),  and player~\(n\) is one of the candidates.
\end{lemma}
\begin{proof}
By \autoref{l:candidatesWin}, every candidate's position is  the same and player~\(n\) is one of the candidates. 

\begin{step}\label{s:atLeastTwoCandidates}
In every subgame perfect equilibrium at least two players are candidates.
\end{step}
\begin{stepproof}
 Suppose that player~\(n\) is the only candidate.  Consider a deviation by  player~\(n-1\)    to enter at \(m^*(X,(p_i)_{i=1}^n)\).  If, following this deviation, player~\(n\) enters at a position different from \(m^*(X,(p_i)_{i=1}^n)\) then her probability of winning is zero (by the definition of \(m^*(X,(p_i)_{i=1}^n)  \) and  \autoref{a:majorityWins}); if she enters at \(m^*(X,(p_i)_{i=1}^n)\) then she and player~\(n-1\) each win with probability~\(\smallfrac{1}{2}\) by \autoref{a:anonymity}. Thus following player~\(n-1\)'s deviation, the best action of player~\(n\) is to enter at \(m^*(X,(p_i)_{i=1}^n)\), in which case  player~\(n-1\)  wins with probability~\(\smallfrac{1}{2}\), making her deviation profitable.
\end{stepproof}
\begin{step}\label{s:commonPositionM}
In every subgame perfect equilibrium every candidate's position is \(m^*(X,(p_i)_{i=1}^n)\).
\end{step}
\begin{stepproof}
 Suppose that the candidates' common position is not \(m^*(X,(p_i)_{i=1}^n)\) and that player~\(n\)  deviates to enter at \(m^*(X,(p_i)_{i=1}^n)\).   If \(m\in X\), so that \(m^*(X,(p_i)_{i=1}^n)=m\), or \(M(X)\) (defined in (\ref{e:Mx})) contains a single position, \(n\)'s vote share exceeds \(\smallfrac{1}{2}\), so that by \autoref{a:majorityWins} she wins the election with probability~\(1\). If \(M(X)\) contains two positions and two or more of the other players are candidates, \(n\)'s vote share either exceeds \(\smallfrac{1}{2}\) (if the other candidates' common position is not in \(M(X)\)) or equals \(\smallfrac{1}{2}\) and exceeds the vote share of each of the other candidates (if the other candidates' common position is in \(M(X)\)). In both cases, player~\(n\) wins with probability~\(1\) by   \autoref{a:majorityWins}. Finally,  if \(M(X)\) contains two positions and exactly one of the other players is a candidate, player~\(n\)'s probability of winning is \(1\) by the definition of \(m^*(X,(p_i)_{i=1}^n)\) and  \autoref{a:majorityWins}.  Thus in every case player~\(n\)'s deviation raises her probability of winning.
\end{stepproof}
These two steps establish the result.
\end{proof}

\subsection{Plurality rule}

For any terminal history~\(a\), denote by \(W(a)\)  the set of candidates whose vote share is maximal:
\begin{equation}\label{e:Wa}
W(a)=\{i\in N : a_i\in X\text{ and } v_i(a) \ge v_j(a)\text{ for all }j\in N\setminus\{i\}\},
\end{equation}
where \(v_i\) is given in (\ref{e:vi}).

The next assumption, which implies \autoref{a:majorityWins}, is a distinguishing feature of plurality rule: only candidates whose vote shares are maximal win with positive probability.

\begin{assumption}[Win only if vote share maximal]\label{a:winnersSubset}
If \(p_i(a)>0\) then \(i\in W(a)\).
\end{assumption}

My final assumption is that
 the set \(X\) of possible positions contains points close to the median of \(F\). Specifically,  \(X\)  contains a point \(x\) less than \(m\) such that the midpoint of \(x\) and \(m\) exceeds \(F^{-1}(\smallfrac{1}{3})\) and also a point \(y\) greater than \(m\) such that the midpoint of \(m\) and \(y\) is less than \(F^{-1}(\smallfrac{2}{3})\). (Note that \(F^{-1}(\smallfrac{1}{3})\) and \(F^{-1}(\smallfrac{2}{3})\) are well-defined because \(F\) is nonatomic with support an interval.) That is, \(X\) contains a point in \((F^{-1}(\smallfrac{1}{3})-(m-F^{-1}(\smallfrac{1}{3})),m)\), or \(({2F^{-1}(\smallfrac{1}{3})-m},\allowbreak m)\), and a point in \((m,2F^{-1}(\smallfrac{2}{3})-m)\).  This condition is illustrated in \autoref{f:X} and stated precisely as follows.
\begin{assumption}[Rich domain]\label{a:richX}
The set \(X\) of positions contains a point in \(({2F^{-1}(\smallfrac{1}{3})-m},\allowbreak m)\) and a point in \((m,2F^{-1}(\smallfrac{2}{3})-m)\).
\end{assumption}
\psset{yunit=1mm,xunit=1.4mm}
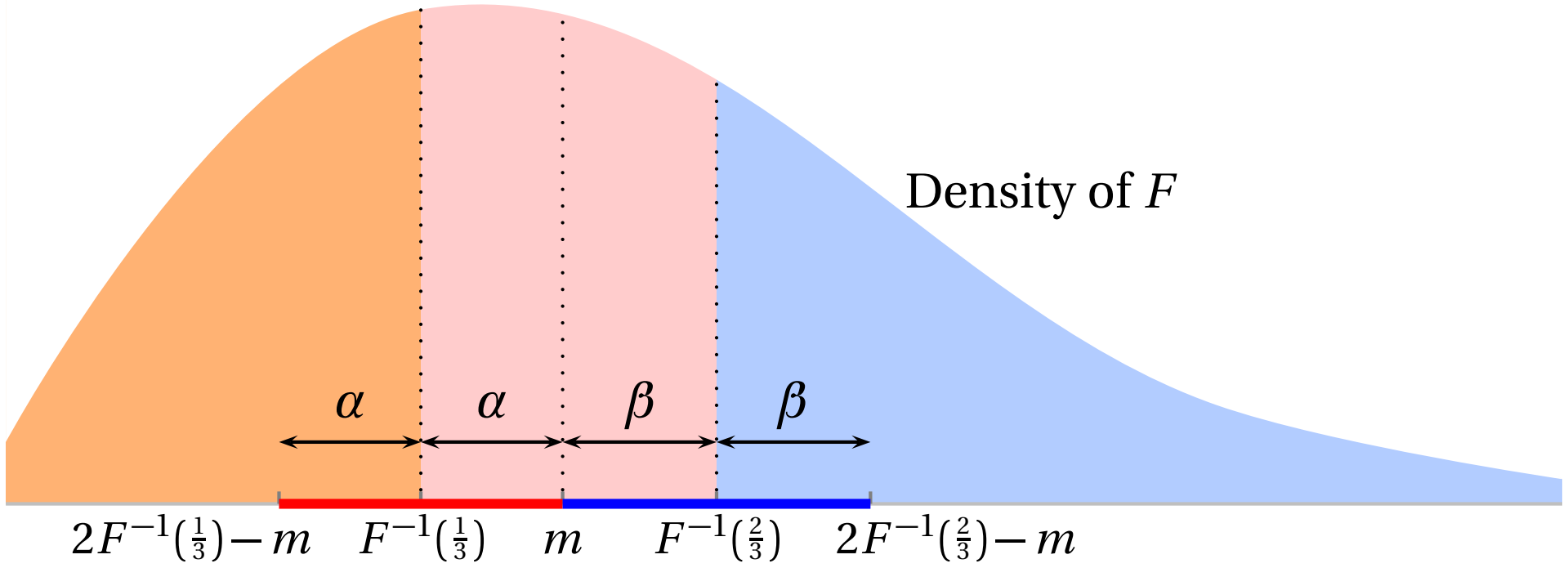
\begin{figure}[tb]
\hspace*{\fill}
\begin{pspicture}(0,5)(90,51)


\psline[linestyle=none,fillstyle=solid,fillcolor=lightblue](41.1,10)(90,10)(90,12)(41.1,51)
\psline[linestyle=none,fillstyle=solid,fillcolor=lightred](41.1,10)(24,10)(24,51)(41.1,51)
\psline[linestyle=none,fillstyle=solid,fillcolor=lightorange](0,10)(24,10)(24,51)(0,51)
\pscustom[linestyle=none]{%
      \pscurve(0,15)(24,50)(70,18)(90,12)               
      \gsave
      \psline[linestyle=none](50,52)(0,52)
      \fill[fillstyle=solid,fillcolor=white]
      \grestore
}

\mjoaxis(0,10)(90,10)

\psline[linecolor=gray](15.8,10)(15.8,11)
\psline[linecolor=gray](24,10)(24,11)
\psline[linecolor=gray](32.2,10)(32.2,11)
\psline[linecolor=gray](41.1,10)(41.1,11)
\psline[linecolor=gray](50,10)(50,11)

\rput[B](10.8,6){\small\(2F^{-1}(\smallfrac{1}{3})-m\)}
\rput[B](24,6){\small\(F^{-1}(\smallfrac{1}{3})\)}
\rput[B](32.2,6){\small\(m\)}
\rput[B](41.1,6){\small\(F^{-1}(\smallfrac{2}{3})\)}
\rput[B](55,6){\small\(2F^{-1}(\smallfrac{2}{3})-m\)}

\psline[linestyle=dotted](24,11)(24,50)
\psline[linestyle=dotted](32.2,11)(32.2,49)
\psline[linestyle=dotted](41.1,11)(41.1,44)

\psline{<->}(15.8,15)(24,15)
\rput[B](19.9,17){\(\alpha\)}
\psline{<->}(24,15)(32.2,15)
\rput[B](28.1,17){\(\alpha\)}

\psline{<->}(32.2,15)(41.1,15)
\rput[B](36.75,17){\(\beta\)}
\psline{<->}(41.1,15)(50,15)
\rput[B](45.55,17){\(\beta\)}

\psline[linecolor=red,linewidth=0.8mm](15.8,10)(32.2,10)
\psline[linecolor=blue,linewidth=0.8mm](32.2,10)(50,10)

\rput[l](52,35){Density of \(F\)}

\end{pspicture}\hspace*{\fill}%
\caption[]{An illustration of \autoref{a:richX}  for a distribution~\(F\) that has a density. The assumption requires that \(X\)  contain a point in \((2F^{-1}(\smallfrac{1}{3})-m,m)\) (the red interval) and a point in \((m,2F^{-1}(\smallfrac{2}{3})-m)\) (the blue interval).}\label{f:X}
\end{figure}

My main result for election games with one-dimensional sets of positions is that under Assumptions~\ref{a:anonymity}--\ref{a:richX} in any subgame perfect equilibrium only players~1 and \(n\) enter, and they do so at one of the positions in \(X\) closest to the median of the voters' favorite positions.

\begin{proposition}\label{p:generalOneDimension}
Let \(\langle\langle X,n,c,b,(p_i)_{i=1}^n\rangle,F\rangle\) be a \myHyperlink{d:oneDimElectionGameWithVoterDist}{one-dimensional election game with a voter distribution}. If this game  satisfies  Assumptions~\ref{a:anonymity}, \ref{a:winnersSamePosition}, \ref{a:winnersSubset}, and \ref{a:richX} then it   has a  unique subgame perfect equilibrium outcome, and in this outcome  players~\(1\) and \(n\) are candidates at  \(m^*(X,(p_i)_{i=1}^n)\) and players \(2\),~\ldots, \(n-1\) do not compete in the election.
\end{proposition}
\begin{proof}
Denote the game by \(\Gamma\). By  \autoref{l:atLeastTwoCandidates}, in every subgame perfect equilibrium of \(\Gamma\), player~\(n\) and at least one other player are  candidates and their  common position is \(m^*(X,(p_i)_{i=1}^n)\).%
\setcounter{step}{0}%
\begin{step}\label{s:basic4}
In  every subgame perfect equilibrium of\/ \(\Gamma\), player~\(n\) and exactly one other player are  candidates.
\end{step}

\begin{stepproof}
Consider an equilibrium with  two or more  candidates in addition to player~\(n\).  Suppose without loss of generality that   \(m^*(X,(p_i)_{i=1}^n)\le m\) and that   player~\(n\)  deviates to a  position  \(y\in X\cap (m,2F^{-1}(\smallfrac{2}{3})-m)\). (Such a position exists by \autoref{a:richX}.) Then her vote share is
\[\textstyle 1-F(\smallfrac{1}{2}(m^*(X,(p_i)_{i=1}^n)+y))> 1-F(\smallfrac{1}{2}(m+2F^{-1}(\smallfrac{2}{3})-m))=\smallfrac{1}{3}.\]
At least two candidates still occupy the position~\(m^*(X,(p_i)_{i=1}^n)\), so that player~\(n\)'s vote share exceeds that of every other candidate, making her the unique member of \(W(a)\), so that by \autoref{a:winnersSubset} she  wins with probability~\(1\), obtaining the  payoff  \(b-c\).
Her previous payoff was  at most \(\smallfrac{1}{3}b-c\), so that her  deviation is profitable.

Thus in no subgame perfect equilibrium are there three or more candidates, so that in every equilibrium exactly one player in addition to \(n\) is a candidate.
\end{stepproof}
\begin{step}\label{s:basic6}
In every subgame perfect equilibrium of\/ \(\Gamma\), players~1 and \(n\), and no other players, are candidates.
\end{step}

\begin{stepproof}
Suppose that \(\Gamma\) has  a subgame perfect equilibrium in which player~1 is not a candidate. Consider the subgame following player~1's deviation to become a candidate at \(m^*(X,(p_i)_{i=1}^n)\).  If no other player enters, player~\(1\) wins outright. Otherwise, in a subgame perfect equilibrium of the subgame every player in \(\{2,\dots,n\}\) who becomes  a candidate wins with positive probability (otherwise she can profitably deviate by exiting, obtaining the payoff \(0\) rather than  \(-c\)).  Thus by \autoref{a:winnersSamePosition},  the position of every such player is the same. If this position differs from  \(m^*(X,(p_i)_{i=1}^n)\), the candidates other than player~1 lose, by the definition of \(m^*(X,(p_i)_{i=1}^n)\) and \autoref{a:winnersSubset}. Thus the common position of the candidates other than player~1 is the same as player~1's position, so that by \autoref{a:anonymity}, all candidates, including player~\(1\), win with the same positive probability. Hence player~1's deviation to become a candidate is profitable.  Thus \(\Gamma\) has no subgame perfect equilibrium in which player~1 is not a candidate.
\end{stepproof}
These two steps establish the result.
\end{proof}

\subsubsection{Ties broken by a mediator}\label{s:mediator}
Suppose that for each action profile~\(a\) the winner of the election is selected by a mediator from the set \(W(a)\) of candidates~\(i\) for whom the vote share \(v_i(a)\) is highest. The mediator  chooses the position she most prefers from those chosen by the candidates in this set and selects each of the candidates occupying that position with the same probability. Assume that  the mediator's preference relation over \(X\) is strict: she is not indifferent between any two positions.  (For example, if \(X=\realR\) then for some  strictly quasiconcave (single-peaked) function \(u\) on \(\realR\), she may choose the smallest position~\(x\) among those for which   \(u(x)\) is largest.)  The resulting functions \(p_i\) satisfy Assumptions~\ref{a:anonymity}--\ref{a:winnersSubset}.
\subsubsection{Finite set of possible positions}\label{s:randomGrid}
Alternatively, suppose that the set \(X\) of positions is finite and has the property that for no action profile~\(a\) is there a tie for the largest vote share \(v_i(a)\) between candidates at different positions.  
If the winner is selected equi-probably from \(W(a)\)  (all of whose \hbox{members} must have the same position) then again the resulting functions \(p_i\) satisfy Assumptions~\ref{a:anonymity}--\ref{a:winnersSubset}. Intuition suggests that if  for some positive integer~\(k\) the set \(X\) is the result of \(k\) independent draws from a nonatomic distribution over \(\realR\), then  \autoref{a:winnersSamePosition} (no dispersed ties) holds with probability~\(1\) and, if the distribution assigns positive probability to both   \(({2F^{-1}(\smallfrac{1}{3})-m},\allowbreak m)\) and  \((m,2F^{-1}(\smallfrac{2}{3})-m)\),  \autoref{a:richX} (rich domain) holds with probability approaching \(1\) as \(k\) increases without bound.

\bibliographystyle{mjo}


\begin{thebibliography}{6}
\newcommand{\enquote}[1]{``#1''}
\providecommand{\natexlab}[1]{#1}
\providecommand{\url}[1]{\texttt{#1}}
\providecommand{\urlprefix}{}
\providecommand{\urlaccessed}{accessed}
\providecommand{\bibAnnoteFile}[1]{%
  \IfFileExists{#1}{\begin{quotation}\noindent\textsc{Key:} #1\\
  \textsc{Annotation:}\ \input{#1}\end{quotation}}{}}
\providecommand{\bibAnnote}[2]{%
  \begin{quotation}\noindent\textsc{Key:} #1\\
  \textsc{Annotation:}\ #2\end{quotation}}
  \providecommand{\doi}{\begingroup \urlstyle{tt}\Url}

\bibitem[{Correa and Osborne(2026)}]{CorreaOsborne2026}
Correa, Jos\'e and Martin~J. Osborne (2026), \enquote{Non-median outcomes in the
  subgame perfect equilibria of a model of sequential electoral competition:
  counterexamples to a conjecture}. Unpublished paper.
\input{CorreaOsborne2026}

\bibitem[{Dagaev(2026)}]{Dagaev2026}
Dagaev, Dmitry (2026), \enquote{Sequential candidate entry: a counterexample to
  the {O}sborne-{K}ats conjecture}. Working paper, Social Science Research
  Network, \urlprefix\url{https://ssrn.com/abstract=7767800}.
\input{Dagaev2026}

\bibitem[{Droop(1881)}]{Droop1881JSSL}
Droop, Henry~R. (1881), \enquote{On methods of electing representatives}.
  \emph{Journal of the Statistical Society of London}, 44, Part II, 141--196,
  \href{https://doi.org/10.2307/2339223}{\doi{10.2307/2339223}}.
\input{Droop1881JSSL}

\bibitem[{Hotelling(1929)}]{Hotelling1929EJ}
Hotelling, Harold (1929), \enquote{Stability in competition}. \emph{Economic
  Journal}, 39, 41--57,
  \href{https://doi.org/10.2307/2224214}{\doi{10.2307/2224214}}.
\input{Hotelling1929EJ}

\bibitem[{Osborne(2025)}]{Osborne2025}
Osborne, Martin~J. (2025), \emph{Models in political economy}. Open Book
  Publishers, Cambridge, UK,
  \href{https://doi.org/10.11647/OBP.0490}{\doi{10.11647/OBP.0490}}.
\input{Osborne2025}

\bibitem[{Riker(1982)}]{Riker1982APSR}
Riker, William~H. (1982), \enquote{The two-party system and {D}uverger's {L}aw:
  an essay on the history of political science}. \emph{American Political
  Science Review}, 76, 753--766,
  \href{https://doi.org/10.2307/1962968}{\doi{10.2307/1962968}}.
\input{Riker1982APSR}

\end{thebibliography}

\end{document}